\documentclass[ reprint,
nofootinbib,
 amsmath,amssymb,
 aps,
]{revtex4-2}
\usepackage{xcolor}
\usepackage{graphicx}
 \usepackage{dcolumn}
\usepackage{bm}
\usepackage{multirow}
\usepackage{amsmath}
\usepackage{comment}
\usepackage{enumerate}
\usepackage{soul}
\usepackage{hyperref}
\newcommand{\be}{\begin{equation}}
\newcommand{\ee}{\end{equation}}
\newcommand{\beq}{\begin{equation}}
\newcommand{\eeq}{\end{equation}}
\newcommand{\ba}{\begin{aligned}}
\newcommand{\ea}{\end{aligned}}

\newcommand{\bea}{\begin{eqnarray}}
\newcommand{\eea}{\end{eqnarray}}

\newcommand{\cC}{\mathcal{C}}

\newcommand{\cN}{\mathcal{N}}

\newcommand{\cF}{\mathcal{F}}

\newcommand{\cQ}{\mathcal Q}

\newtheorem{thm}{Theorem}
\newtheorem{cor}[thm]{Corollary}

\begin{document}

\begin{flushright}
{\tt\normalsize ZMP-HH/26-43}\\
\end{flushright}

\title{Positivity theorems for 5d supergravities and their role in Quantum Gravity}
\author{Vicente Cort\'es$^{1,3}$}
\author{Lukas Kaufmann$^{2,3}$}
\author{David Lindemann$^{1,3}$}
\author{Timo Weigand$^{2,3}$}


\affiliation{%
 \vspace{6pt} $^1$ Fachbereich Mathematik, Universit\"at Hamburg,\\
 Bundesstra\ss e 55, 20146 Hamburg, Germany,
 \vspace{6pt}\\
 $^2$ II. Institut f\"ur Theoretische Physik, Universit\"at Hamburg,\\ Notkestra\ss e 9, 22607 Hamburg, Germany
\vspace{6pt}\\ 
 $^3$ Zentrum f\"ur Mathematische Physik, Universit\"at Hamburg\\
 Bundesstra\ss e 55, 20146 Hamburg, Germany \vspace{6pt}
 }

\date{\today}

\begin{abstract}

We establish new positivity theorems for general five-dimensional $\cN=1$ supergravity theories. In particular, we define the notion of a tension functional on a projective special real manifold $M$ and show that it is non-negative, vanishing only at infinite distance boundaries. If $M$ is the vector multiplet moduli space of a five-dimensional ${\cal N}=1$ supergravity theory, the tension functional has a natural interpretation in terms of the gravitationally coupled solitonic BPS string solutions of the supergravity. Our results imply the existence of a K\"ahler basis for the vector multiplet moduli in which the cubic Chern--Simons couplings are non-negative. Combined with previous work, this severely constrains the universal behaviour of the gauge couplings in infinite distance limits in the vector multiplet moduli space of any five-dimensional supergravity, in precise agreement with the Emergent String Conjecture. It also implies polynomial volume growth for any projective special real manifold whenever its index cone is finitely generated. The mathematical details of our geometric proofs are presented in a companion paper. 
\end{abstract}

\maketitle

\section{Introduction}\label{sec:intro}
Supergravity theories in five dimensions have attracted considerable interest over the years. In this article, we focus on theories with eight real supercharges \cite{Gunaydin:1983bi}, 5d ${\cal N}=1$ supergravities in short. A special class of such theories arises as the low-energy limit of M-theory compactified on Calabi--Yau threefolds, whose K\"ahler moduli space encodes the vector multiplet moduli of the supergravity theory. More generally, it is an important open question under which conditions a supergravity theory admits a consistent ultra-violet completion, for example in M-theory. Narrowing down the consistency conditions imposed by quantum gravity represents, in fact, a major line of research \cite{Vafa:2005ui} reviewed e.g.\ in \cite{Palti:2019pca,Agmon:2022thq, Grana:2021zvf,vanBeest:2021lhn}.

A natural starting point to address this question is by first understanding the asymptotic regions in moduli space, which typically correspond to the regime of weak coupling. Near infinite distance boundaries of moduli space, general arguments point to very characteristic, universal behaviour \cite{Ooguri:2006in,Lee:2019oct}. More precisely, it has been proposed that the asymptotic limits of any consistent effective field theory should correspond to either a decompactification or to a weak coupling limit of a fundamental string theory \cite{Lee:2019oct}. Consequences of this dichotomy at infinite distance have been studied for example in \cite{Etheredge:2022opl,Agmon:2022thq,Castellano:2023stg,Castellano:2023jjt,Etheredge:2024tok,Baines:2025upi,Baines:2026aug,Grieco:2026yip,Aoufia:2026ztl,Etheredge:2026jun}. Within the vector multiplet moduli sector of a 5d ${\cal N}=1$ supergravity, these two possibilities are distinguished by a characteristic scaling behaviour of the gauge couplings of the vector and tensor fields, which we briefly review in Section \ref{sec:limits} (see in particular \eqref{eq:rel1} and \eqref{eq:rel2}).  This raises the interesting question whether there are supergravity theories which deviate from this asymptotic behaviour and hence violate the so-called Emergent String Conjecture \cite{Lee:2019oct}.

In \cite{Kaufmann:2024gqo}, under certain physics assumptions the asymptotic scaling of the gauge couplings of any 5d ${\cal N}=1$ supergravity was, in fact, shown to precisely follow the pattern expected by the Emergent String Conjecture. The key input for the proof was the existence of a suitable basis in which the cubic Chern--Simons couplings, as defined via the prepotential, are non-negative. The existence of such a {\it K\"ahler basis} could be deduced from the fact that the tension of certain solitonic string solutions, called supergravity strings in \cite{Katz:2020ewz,Kim:2024tdh}, is non-negative throughout moduli space and vanishes only at infinite distance boundaries---provided these strings exist as physical solitonic objects in the theory. This latter assumption amounts to a certain version of the BPS completeness hypothesis \cite{Polchinski:2003bq}, whose failure to hold would therefore indicate that the effective theory cannot be completed into a consistent quantum gravity. 

In this paper, and its companion \cite{david-vicente-math}, we show that the existence of a K\"ahler basis is, in fact, guaranteed for any 5d ${\cal N}=1$ supergravity theory by general geometric properties of the vector multiplet moduli space. As a result, also the universal behaviour at infinity in vector multiplet moduli space observed in \cite{Kaufmann:2024gqo} is a property of the supergravity theory per se and cannot be violated in any such theory. In combination with the analysis in \cite{Gendler:2026icl}, this also has interesting implications for the asymptotic volume growth of the vector multiplet moduli space modulo important additional assumptions which we will discuss.
 
The vector multiplet moduli space $M_n$ of a 5d ${\cal N}=1$ supergravity theory is a projective special real (PSR) manifold. Inspired by the form of the supergravity string tension, we introduce the notion of a tension functional, \eqref{eq:tension}, on a PSR manifold. The key result, see Theorems \ref{thm:positivity} and \ref{thm:sugra-cone}, is that this functional is non-negative over the positive cone $U_n = \mathbb R_{>0} M_n$, also called index cone, and only vanishes at infinite distance.  These properties of the tension functional are, a priori, not obvious. From a physics perspective, they follow if one is willing to assume the existence of a physical BPS supergravity string \cite{Katz:2020ewz} along every ray of $U_n$ \cite{Kaufmann:2024gqo}.
  Theorems \ref{thm:positivity} and \ref{thm:sugra-cone} replace this a priori non-trivial assumption. At a technical level, the positivity of the tension functional at finite distance follows by realising that every connected component of $U_n$ is convex, a key result which we prove in detail in the companion paper \cite{david-vicente-math}.

After introducing some background on PSR manifolds in Section \ref{sec:PSR}, we summarise in Section \ref{sec:facts} a number of technical results from \cite{david-vicente-math}; these will allow us to prove the main positivity results, Theorems \ref{thm:positivity} and \ref{thm:sugra-cone}, in Section \ref{sec:Main}. In Section \ref{sec:SNC} we comment on possible compactifications of PSR manifolds. We then connect Theorems \ref{thm:positivity} and \ref{thm:sugra-cone} to the existence of a K\"ahler basis in Section \ref{sec:limits}, which underlies the classification of infinite distance limits in \cite{Kaufmann:2024gqo}. 
 We also stress that the polynomial volume growth, established recently \cite{Gendler:2026icl} for PSR manifolds describing the K\"ahler moduli space of Calabi--Yau threefolds, holds for general PSR manifolds whenever the index cone is finitely generated.
 The physical interpretation of the positivity theorems in terms of the supergravity strings of \cite{Katz:2020ewz} is elucidated in Section \ref{sec:physics}, where we also compare our findings to projective special K\"ahler manifolds and summarise some of the remaining constraints for a PSR manifold to appear as a moduli space in quantum gravity.

\section{Five-dimensional \texorpdfstring{$\cN=1$}{N=1} supergravities} \label{sec:PSR}
The geometry of the vector multiplet moduli space of 5d $\cN=1$ supergravity theories has been characterised in~\cite{Gunaydin:1983bi}. At the two-derivative level, the action is completely specified by a fully-symmetric tensor $C_{IJK}$, where $I,J,K=0,\dots,n$ and $n$ denotes the number of vector multiplets. The bosonic part of the action reads
\begin{align}\label{eq:action}
    \begin{split}
        S=&\int_{\mathbb{R}^{1,4}}\bigg(  \frac{M_{\rm Pl}^3}{2}\star R-\frac{M_{\rm Pl}^3}{4}g_{ij}{\rm d}\phi^i\wedge\star{\rm d}\phi^j \\
        & -\frac{M_{\rm Pl}}{4}f_{IJ}F^I\wedge\star F^J-\frac{C_{IJK}}{12}A^I\wedge F^J\wedge F^K\bigg)\,,
    \end{split}
\end{align}
where $\phi^i$, $i=1,\dots,n$, denote the real vector multiplet scalars and $F^I={\rm d}A^I$ collectively denote the field strengths of the ${\rm U}(1)$ gauge fields of the vector multiplets as well as the graviphoton from the gravity multiplet. Notice that gauge invariance of the action requires $C_{IJK}\in\mathbb{Z}$. The gauge kinetic function $f$ and the moduli space metric $g$ are determined by the cubic couplings $C_{IJK}$ as follows: In terms of the homogeneous cubic prepotential $\cF:\mathbb{R}^{n+1}\to\mathbb{R}$, 
\begin{equation} \label{eq:prepotential-def}
    \cF(X)=\frac{1}{6}C_{IJK}X^IX^JX^K\,,
\end{equation}
the gauge kinetic function $f$ reads 
\begin{equation}\label{eq:gaugekin}
    f_{IJ}=\cF_I\cF_J-\cF_{IJ}=-\partial^2\log(\cF)\big\vert_{\cF=1}\,,
\end{equation}
where $\cF_I$ denotes the derivative of $\cF$ with respect to $X^I$.\footnote{Throughout this section, all derivatives of $\cF$ and $\cF$ itself are evaluated at $X\in M_n$. For readability we mostly leave this implicit.} The moduli space metric $g_{ij}$ is given by the pullback
\begin{equation}\label{eq:metric}
    g_{ij}=\frac{\partial X^I}{\partial \phi^i}\frac{\partial X^J}{\partial\phi^j}f_{IJ}\,.
\end{equation}
The vector multiplet moduli space $M_n$ is then given by the submanifold~\cite{Gunaydin:1983bi}
\begin{equation} \label{eq:Mn-def}
    M_n := \{X\in\mathbb{R}^{n+1}\,\vert\,\cF(X)=1\,,\,-\partial^2\cF(X)\vert_{\cF=1}\,\,{\rm pos.\,\,def.}\}
\end{equation}
inside $\mathbb{R}^{n+1}$, with the physical scalars $\phi^i$ entering the action~\eqref{eq:action} acting as coordinates of $M_n$.
Note that $-\partial^2\log(\cF)\big\vert_{\cF=1}$ is positive definite if and only if $-\partial^2(\cF)\big\vert_{\cF=1}$ is, as guaranteed by \eqref{eq:Mn-def}.
As a result, along $M_n$ both the gauge kinetic matrix $f_{IJ}$ and also the moduli space metric $g_{ij}$ are positive definite.


\subsection{Hyperbolic viewpoint}
Positive definiteness of $-\partial^2\log\cF$ on the hypersurface $\cF=1$ is in fact equivalent to the Hessian $\partial^2\cF$ of $\cF$ having signature $(1,n)$ on the positive cone
\begin{equation} \label{def:cone}
    U_n=\mathbb{R}_{>0}M_n 
\end{equation}
over moduli space. To see this, we split the tangent bundle $TU_n$ into the tangent bundle $TM_n$ and the normal bundle $NM_n$. For $X\in M_n$ and $v\in T_XM_n$ we know that by definition $v^I\cF_I=0$ (as ${\cal F}$ does not change in the tangent directon). Together with positive definiteness of $f_{IJ}$, this implies that
\begin{equation}
    0 < f(v,v)=-v^I\cF_{IJ}v^J\,.
\end{equation}
The normal space $N_XM_n$ is spanned by $X\in M_n$ itself, which satisfies 
\begin{equation}
  X^I\cF_{IJ}X^J=6 {\cal F}|_{{\cal F} =1} = 6 >0\,,
\end{equation}
where we have used homogeneity of $\cF$, $X^I\cF_I=3$, or simply \eqref{eq:prepotential-def}.  Altogether this shows that $\partial^2\cF$ has indeed signature $(1,n)$ on $U_n$. The opposite direction follows similarly.

\begin{figure*}[t]  
  \centering
  \includegraphics[width=\textwidth]{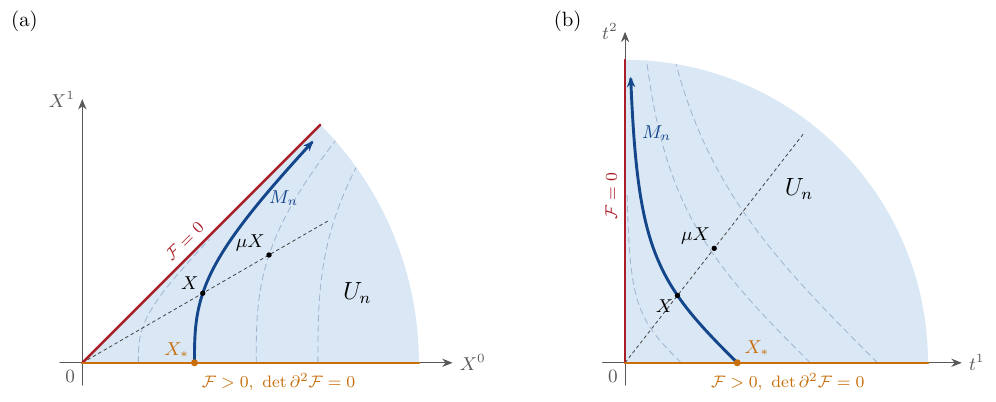}
  \caption{The cone $U_n=\mathbb{R}_{>0}M_n$ and its boundary for the example $\cF=(X^0)^3-(X^1)^3$ ($n=1$). (a)~In the coordinates $X^0,X^1$ the PSR manifold $M_n=\{\cF=1\}\cap{\rm hyp}(\cF)$ (solid blue) and its rescalings $\{\cF=c\}$ (dashed) foliate $U_n$, with $X\sim\mu X$ for all $\mu\in\mathbb{R}_{>0}$. $M_n$ escapes to a non-singular infinite distance boundary along the wall $\cF=0$, and ends at the finite-distance point $X_\ast$ on the wall where $\cF>0$ and $\det\partial^2\cF=0$.
  (b)~The same in the Kähler basis (see Section \ref{sec:Kahler}) $t^1=X^0-X^1$, $t^2=X^1$, where $\cF=(t^1)^3+3(t^1)^2t^2+3t^1(t^2)^2$ and $U_n=\{t^1,t^2>0\}$. This figure was generated using Claude Opus 5.5.}
  \label{fig:psr-cone}
\end{figure*}

The points in $\mathbb R^{n+1}$ where ${\rm sign}(\partial^2\cF(X))  = (1,n)$ are called hyperbolic points and define the space
\begin{equation} \label{eq:signature}
    {\rm hyp}(\cF) = \{X\in\mathbb{R}^{n+1}\,\vert\, {\rm sign}(\partial^2\cF(X))  = (1,n) \} \,.
\end{equation}
Hence, $M_n$ is equivalently given by
\begin{eqnarray}
    M_n &=& {\rm hyp}_1(\cF) \\
    &=& \{X\in\mathbb{R}^{n+1}\,\vert\,\cF(X)=1 \} \cap {\rm hyp}(\cF)  \,.
\end{eqnarray}
Manifolds of this form are called {\it projective special real} (PSR). 
Note that ${\rm hyp}({\cal F})|_{{\mathcal {F}} > 0}$ coincides with the cone $U_n$ defined in \eqref{def:cone}. In the following, we will assume that $M_n$ and $U_n=\mathbb{R}_{>0} M_n$ are fixed connected components of ${\rm hyp}_1(\cF)$ and ${\rm hyp}(\cF)$, respectively. This distinction is essential in the proof of Theorem~\ref{thm:positivity}~\cite{david-vicente-math}.

In the special case where ${\cal F}$ describes the intersection polynomial of a Calabi--Yau threefold, the cone $U_n$ coincides with (a connected component of) the so-called index cone \cite{Wilson:2003vb}, whose defining property is the Lorentzian signature \eqref{eq:signature} together with ${\cal F}>0$.\footnote{Recall  that the K\"ahler cone of a Calabi--Yau threefold is a subcone of the index cone; for later purposes note that its boundaries at infinity are in general contained in the boundaries at infinity of the index cone.} For this reason, we will sometimes refer to $U_n$ as the {\it index cone} also in the more general case of a PSR manifold $M_n$ without an underlying Calabi--Yau interpretation.

\subsection{Finite and infinite distance boundaries}
To study the asymptotic behaviour of the supergravity near boundaries of the moduli space $M_n$, it is convenient to use a more projective formulation in terms of the cone \eqref{def:cone} over moduli space, see also~\cite{Rudelius:2023odg}. Instead of working on the fixed hypersurface $\{\cF=1\}$, we drop this constraint and rather identify coordinates under positive rescaling, i.e.
\begin{equation}\label{eq:proj-coord}
    X^I\sim \mu X^I\,\quad \forall \mu\in\mathbb{R}_{>0}\,.
\end{equation}
The expressions for the gauge kinetic function~\eqref{eq:gaugekin} and moduli space metric~\eqref{eq:metric} are modified slightly to include non-trivial powers of the prepotential $\cF$ in their denominators. We refer to~\cite{Rudelius:2023odg} for the precise formulas. The upshot of this projective formulation is a simple characterisation of finite and infinite distance boundaries: 

A point $X\in\partial\overline{U}_n\setminus\{0\}$ is
\begin{itemize}
    \item an {\it infinite} distance point if $\cF(X)=0$, and
    \item a {\it  finite} distance point if $\cF(X) >0$. At finite distance boundaries the metric degenerates since $\det(\partial^2_X\cF)=0$.
\end{itemize}
Figure~\ref{fig:psr-cone} exemplifies these notions for the geodesically incomplete PSR curve specified by $\cF=(X^0)^3-(X^1)^3$.

That boundary points with $\cF=0$ lie at infinite distance follows from the length estimates of Lemma 1.15 in~\cite{Cortes:2014cns}; conversely, infinite-distance points necessarily have $\cF=0$, as can be seen from the expressions in~\cite{Heidenreich:2020ptx}. Points with $\cF>0$ lie at finite position on $\{\cF=1\}$, where the metric is bounded, and hence at finite distance.

Furthermore, we recall from~\cite{Lindemann:2019afz} that $M_n$ is called {\it singular at infinity} if there exists a boundary point $X_0\in\partial\overline{U}_n\setminus\{0\}$ where
\begin{equation} \label{fn:sing_at_infty}
    {\rm d}\cF_{X_0}=0 \,.
\end{equation}
By homogeneity of $\cF$, such $X_0$ is necessarily an infinite distance point.

\section{Three technical facts}\label{sec:facts}
In the following sections, we will make use of several technical results whose proofs can be found in the companion paper~\cite{david-vicente-math}.
\begin{itemize}
    \item[I.] The hyperbolic points of the prepotential $\cF$ span the cone ${\rm hyp}(\cF)=U_n$. 
    \cite{david-vicente-math} shows that (each connected component of) $U_n$ is convex, i.e.\ for any two $X_1, X_2 \in U_n$, also $(1-\lambda) X_1 + \lambda X_2 \in U_n$ for all $\lambda \in [0,1]$.
    
    \item[II.] There exists a standard form for homogeneous cubic polynomials~\cite{Gunaydin:1983bi,Lindemann:2019afz}, i.e.\ there exists a linear change of coordinates such that the pullback of the prepotential reads
    \begin{equation}\label{eq:standard-F}
        \cF(X)=x^3-x\langle y,y\rangle+P_3(y)\,,
    \end{equation}
    where $X=(x,\vec{y})\in\mathbb{R}^{n+1}$, $\langle\cdot,\cdot\rangle$ is the standard inner product on $\mathbb{R}^n$ and $P_3:\mathbb{R}^n\to\mathbb{R}$ is another cubic homogeneous polynomial. Furthermore~\cite{Lindemann:2019afz}, the coordinate change can always be chosen so as to map a prescribed point $X\in {\rm hyp}(\cF)$ to the point $(1,\vec{0})\in U_n$.
    
    \item[III.] In the standard form coordinates $(x,\vec{y})$ introduced above, it holds that
    \begin{equation}\label{eq:U-bound}
        \{x=1\}\cap U_n\subset \{1\}\times\{y\,\vert\, \|y\|<R\}\,,
    \end{equation}
    where $R=\sqrt{3}$. If $U_n\cap \{\cF = 1\}$ is not singular at infinity, then one can choose $R<\sqrt{3}$. This is proven 
    in~\cite{david-vicente-math} by restricting to all possible two-planes in $\mathbb{R}^n$ so as to reduce the problem to PSR curves.
\end{itemize}

\section{Main positivity theorems} \label{sec:Main}
Using the three technical facts stated in the previous section we can now formulate the main new results of~\cite{david-vicente-math} and give a brief (non-technical) overview of the corresponding proofs. Both results are concerned with the functional
\begin{equation}\label{eq:tension}
    T:\overline{U}_n\times V\to\mathbb{R}\,,\quad (X,p)\mapsto T_p(X)=p^I\cF_I(X)\,,
\end{equation}
where $V\subseteq\mathbb{R}^{n+1}$. For reasons to be explained in Section~\ref{sec:physics}, we refer to $T$ as {\it tension}.

\subsection{Non-negativity of the tension functional}\label{sec:positivity}
The first result of physical relevance proven in~\cite{david-vicente-math} concerns the maximal domain $V_{\rm max}$ of the second argument such that $T_p(X)$ is non-negative for all $X\in \overline{U}_n$. 

\begin{thm}\label{thm:positivity}
   {\rm (\cite{david-vicente-math})}
    \begin{equation}
        \label{eq:barUn}\overline{U}_n \subseteq V_{\rm max}\,.
    \end{equation}
    Equality holds if and only if $M_n=U_n\cap\{\cF = 1\}$ is geodesically complete.
\end{thm}

To present the main idea behind the proof of this result, we use the standard form~\eqref{eq:standard-F} and write $X=(1,\vec{0})$ (Fact II).\footnote{Recall that $U_n$ is a fixed connected component of the cone ${\rm hyp}(\cF)$. This distinction is essential for the details of the proof of Theorem~\ref{thm:positivity} in~\cite{david-vicente-math}. If one considers instead the tension with $X$ allowed to be in the whole set ${\rm hyp}(\cF)$ or its closure, $V_{\rm max}$ might consist only of the zero vector. A detailed analysis of this problem will be part of future research.} If we can show that $p\in U_n$ can be written as $p=\alpha X+v$ for $\alpha>0$ and $v=(0,\vec{w})\in\mathbb{R}^{n+1}$, then it follows that
\begin{equation}
    T_p(X)=\alpha X^I {\cal F}_I(X) + v^I {\cal F}_I(X) =3\alpha\cF(X)>0\,,
\end{equation}
where the second term vanishes due to the explicit forms of $X$ and $v$ and taking into account the standard form \eqref{eq:standard-F}. This implies that the tension is non-negative for $p\in\overline{U}_n$ and hence proves \eqref{eq:barUn} in Theorem~\ref{thm:positivity}. To show that $p\in U_n$ can indeed be written as $\alpha X+v$, also Facts I and III from the previous section are important. Our goal is to show that $U_n$ is a subset of $\{x>0\}\subset\mathbb{R}^{n+1}$ as then the existence of $\alpha>0$ and $v=(0,\Vec{w})$ such that $p=\alpha X+v$ follows. 
  
We proceed by contradiction and pick $p=(\beta,\vec{p}\,')\in U_n$ with $\beta\leq0$. By the convexity of $U_n$, it follows that $(1-\lambda)X+\lambda p\in U_n$ for all $\lambda\in[0,1]$. Since $\cF$ and its derivatives are homogeneous, we can rescale by $(1-\lambda)^{-1}$ to see that
\begin{equation}
    X+rp\in U_n\quad\forall\,r\geq0\,.
\end{equation}
For $\beta=0$, this contradicts the bound~\eqref{eq:U-bound} of Fact III. Convexity of $U_n$ then implies that also the case $\beta<0$ is excluded.
It follows that $U_n\subset\{x>0\}$. 

The statement that $V_{\rm max} =\overline{U}_n$ if and only ${\rm hyp}_1(\cF)$ is geodesically complete crucially relies  on the results of~\cite{Cortes:2014cns}, namely that geodesic completeness of ${\rm hyp}_1(\cF)$ is equivalent to the topological condition of ${\rm hyp}_1(\cF)$ being closed in the ambient $\mathbb{R}^{n+1}$. 
\cite{david-vicente-math} proves that geodesic completeness of ${\rm hyp}_1(\cF)$ implies $V_{\rm max}=\overline{U}_n$ by relying on the closedness of ${\rm hyp}_1(\cF)$ inside $\mathbb{R}^{n+1}$. An explicit form of $V_{\rm max}$ in the incomplete case is difficult to attain. The only incomplete PSR curve (up to linear equivalence) is shown in Figure~\ref{fig:psr-cone} and for this case 
  \cite{david-vicente-math} finds an explicit expression for $V_{\rm max}$ which is indeed a strict superset of $\overline{U}_1$. 
  $V_{\rm max}$ is computed for a number of incomplete PSR surfaces.
  In the general case, 
  one can reduce to the case $n=1$ by restricting to planes. Even without knowing $V_{\rm max}$ explicitly, it follows that $V_{\rm max}\setminus\overline{U}_n$ is an open set in $\mathbb{R}^{n+1}$ if ${\rm hyp}_1(\cF)$ is incomplete. This proves the claim.

Notice that for this proof to work it is essential that $\cF$ is in standard form~\eqref{eq:standard-F}. This gives, without loss of generality, a concrete prepotential to work with. A rigorous existence proof of this standard form is given in~\cite{Lindemann:2019afz}.

\subsection{Zeroes of the tension functional}\label{sec:vanishing}
For the second main result of~\cite{david-vicente-math}, we consider the tension functional~\eqref{eq:tension} and specify $V=\overline{U}_n$.  The physical question of interest concerns the locus in moduli space where the tension vanishes for $p\in V=\overline{U}_n$.
\begin{thm}\label{thm:sugra-cone}
    {\rm 
    (\cite{david-vicente-math})}\\
    For $p\in \overline{U}_n$, $T_p(X)$ can only vanish at infinite distance boundary points $X\in\partial\overline{U}_n$.
\end{thm}
We can use facts II and III from Section~\ref{sec:facts} to see that the tension cannot vanish at interior points of $U_n$. Indeed, in standard form \eqref{eq:standard-F} with $p=(1,
\vec{0})\in U_n$, it holds that
\begin{equation}
    T_p(X)=3x^2-\langle\vec{v},\vec{v}\rangle\,,
\end{equation}
which, possibly after rescaling to $x=1$, vanishes if and only if
\begin{equation}
    X=0\,\,{\rm or}\,\,X=(1,\vec{v})\,\,{\rm with}\,\,\|\vec{v}\|=\sqrt{3}\,.
\end{equation}
Fact III implies that $X$ must be a boundary point of $\overline{U}_n$. It remains to show that those $X\in \partial\overline{U}_n$ with $T_p(X)=0$ are {\it infinite} distance points. This is automatic in two cases. If $U_n$ is not singular at infinity (see discussion around~\ref{fn:sing_at_infty}), it follows from Fact III that $X = (1, \vec{v})$ with $\|\vec{v}\|= \sqrt{3}$ is not part of $\overline{U}_n$ and therefore that the tension vanishes only at $X=0$, an infinite distance point. Further, if $U_n$ is geodesically complete, all boundaries are at infinite distance. More care is required in the remaining  cases, i.e.\ when $U_n$ is singular at infinity and geodesically incomplete. For $p\in U_n$, it can be shown with more work that $T_p(X)={\rm d}\cF_X(p)=0$ already implies ${\rm d}\cF_X=0$ and with that 
\begin{equation}
    \cF(X)=\frac{1}{3}{\rm d}\cF_X(X)=0\,,
\end{equation}
i.e.\ $X$ lies at infinite distance. For $p\in\partial\overline{U}_n$, the computation can be reduced to the case of $n=1$ and checked case by case using the classification of~\cite{Cortes:2011aj}.

We stress that Theorem~\ref{thm:sugra-cone} presented here is a much weaker version of the results 
 of~\cite{david-vicente-math}, which gives (with much more work) explicit forms of the vanishing sets of the tension for $p\in\overline{U}_n$. For the physical interpretation of Section~\ref{sec:physics}, the explicit form is not crucial.

\section{Simple normal crossing compactifications of PSR manifolds}\label{sec:SNC}
Another interesting property of projective special real manifolds concerns the structure of its infinite distance boundary components. In the closely related setup of projective special K\"ahler (PSK) manifolds, i.e.\ vector multiplet moduli spaces of four-dimensional $\cN=2$ supergravity theories, it was argued in~\cite{Kaufmann:2026rcn} that these infinite distance boundaries have to lie at normal crossing in moduli space. In case these loci meet with some positive order of tangency (which cannot be resolved into normal crossing form), the corresponding supergravity is inconsistent with the notion of dualities as it appears in quantum gravity~\cite{Ooguri:2006in,Lee:2019oct}. The existence of a compactification of a PSK manifold in which all infinite distance boundaries meet normally is therefore a necessary condition for compatibility of the (4d $\cN=2$) supergravity with quantum gravity. As it turns out, for 5d $\cN=1$ supergravities and their associated PSR manifolds, an even stronger condition is true automatically---without further quantum gravitational input: for each (connected component of a) PSR manifold $M_n$ as given in~\eqref{eq:Mn-def}, there exists a compactification $(\overline{M}_n,D)$ whose boundary divisor $D$ is a simple normal crossing (SNC) divisor.

To see this, note that a PSR manifold as given in~\eqref{eq:Mn-def} is defined by polynomial equalities and polynomial inequalities.\footnote{By Sylvester's criterion, positivity of $-\partial^2\log(\cF)$  can be written in terms of polynomial inequalities.} In other words, $M_n$ is an open semi-algebraic subset of the smooth manifold $\{\cF=1\}\subset\mathbb{R}^{n+1}$. By a theorem of Malgrange~\cite{Malgrange1966}, $M_n$ is an affine real-analytic Nash manifold.\footnote{For more details on Nash manifolds we refer to~\cite{rag,shiota1987nash} as well as the concise review~\cite{Shiota1986}.} For spaces of this kind, Corollary I.5.11 of~\cite{shiota1987nash} establishes the existence of an SNC compactification $(\overline{M}_n,D)$.\footnote{The idea is to build a Nash diffeomorphic real algebraic variety $A$ from $M_n$ and then apply Hironaka's resolution theorem for $A$.}

It is interesting to note that the arguments~\cite{Kaufmann:2026rcn} underlying the need for a compactification of PSK manifolds in which infinite distance divisors meet normally are gravitational in nature and therefore concern only the {\it infinite} distance part of the moduli space boundary. The SNC compactification guaranteed to exist for PSR manifolds also includes non-gravitational and strongly coupled {\it finite} distance boundaries. It would be interesting to understand better the physical need for simple normal crossing also for these boundary components.

\section{Application: K\"ahler basis, infinite distance limits and asymptotic volume growth}\label{sec:limits}

\subsection{Existence of a K\"ahler basis} \label{sec:Kahler}
The results presented so far have important implications for the existence of a K\"ahler basis and the resulting classification of infinite distance limits in vector multiplet moduli spaces $M_n$ as performed in~\cite{Kaufmann:2024gqo}. The analysis of~\cite{Kaufmann:2024gqo} rests on three technical assumptions:
\begin{itemize}
    \item[A.1] The tension~\eqref{eq:tension} for certain $p\in V\neq\emptyset$ is non-negative throughout moduli space. 
    \item[A.2] The cone $V_\infty$ consisting of those $p$ for which $T_p(X)$ vanishes only at infinite distance points $X\in\partial\overline{U}_n$ includes $U_n$.
    \item[A.3] The signature of the Hessian $\partial^2_p\cF$ is $(1,n)$  for every $p \in U_n$.
\end{itemize}
In~\cite{Kaufmann:2024gqo}, these assumptions were justified for 5d supergravities with a consistent quantum gravity completion by invoking a version of the BPS completeness hypothesis and relying on properties of so-called supergravity strings. See Section  \ref{sec:physics} for details. The point of the current paper is that no such additional physics assumption is required because A.1, A.2, A.3 hold for {\it every} 5d $\cN=1$ supergravity theory as a consequence of our general results:
Assumption A.1 follows automatically from the PSR geometry as proven in Theorem~\ref{thm:positivity}, while Theorem~\ref{thm:sugra-cone} proves that $V_\infty\supseteq\overline{U}_n$ and hence Assumption A.2 holds generally. Furthermore,  A.3 follows from the supergravity alone, as  discussed after~\eqref{eq:metric}.

The first observation of \cite{Kaufmann:2024gqo} is that from Assumptions A.1, A.2, A.3 one can deduce the following

\begin{cor}\label{cor:positivity}
    {\rm (Appendix A of~\cite{Kaufmann:2024gqo})}\\
    For each simplicial subcone of $U_n$, there exists a basis of coordinates $\tilde{X}^I$, $I=0,1, \ldots, n$, of the ambient $\mathbb{R}^{n+1}$ in which the cubic coefficients of the prepotential are non-negative,
    \begin{equation}\label{eq:F-Kahler_basis}
        \cF(\tilde{X})=\frac{1}{6}\tilde{C}_{IJK}\tilde{X}^I\tilde{X}^J\tilde{X}^K\,,\quad \tilde{C}_{IJK}\geq0\,.
    \end{equation}
    Such a basis is called K\"ahler basis.
\end{cor}
In other words, every PSR manifold $M_n$ (and its associated index cone $U_n$) can be covered by the union of maximally dimensional simplicial {\it K\"ahler subcones} defined by the inequalities $\tilde X^I >0$  $\forall I$ in the coordinates associated with a basis in which \eqref{eq:F-Kahler_basis} holds. Note that in general, it may be required to consider an infinite number of such subcones to cover all of $M_n$ (or $U_n$). Importantly, the faces of these K\"ahler subcones include the boundary at infinity.

\subsection{Infinite distance limits}
In the K\"ahler basis established in Corollary~\ref{cor:positivity}, the analysis of~\cite{Heidenreich:2020ptx} applies, i.e.\ a limit in the vector multiplet moduli space of a 5d $\cN=1$ supergravity lies at infinite distance {\it if and only if} it is a weak coupling limit for the gauge and tensor fields in the vector and gravity multiplets. Furthermore, from \eqref{eq:F-Kahler_basis} it follows~\cite{Kaufmann:2024gqo} that every infinite distance limit in $M_n$ is either a {\it vector limit} or a {\it tensor limit} and therefore, at the level of couplings, is in perfect agreement with the Emergent String Conjecture~\cite{Lee:2019oct}. In more detail, the fastest vanishing 1-form couplings, $\mathfrak{q}_{\rm min}$, and 2-form couplings, $\mathcal{Q}_{\rm min}$,\footnote{For a combination $q_I A^I$ of 1-form gauge fields, ${\mathfrak q}^2 = q_I f^{IJ} q_J$ with $f^{IJ}$ the inverse of gauge kinetic function \eqref{eq:gaugekin}. Similarly, for a combination $p^I B_I$ for the magnetically dual 2-form gauge fields $B_I$, $\cQ_p^2=p^If_{IJ}p^J$.} obey the asymptotic relations \cite{Lee:2019oct,Kaufmann:2024gqo}
\begin{equation} \label{eq:rel1}
    \cQ_{\rm min} \succ \mathfrak{q}_{\rm min}^2  \qquad {(\rm vector \, \,  limit)}  
\end{equation}
or, alternatively, there exists a {\it unique} 2-form coupling with 
\begin{equation} \label{eq:rel2}
    \cQ_{\rm min} \sim  \mathfrak{q}_{\rm min}^2 \qquad {(\rm tensor \, \,  limit)} 
\end{equation}
and all other $\cQ \succ  \mathfrak{q}_{\rm min}^2$ parametrically.
The first case is consistent with a decompactification limit and the second with a weakly coupled (emergent) string limit. In both cases, the specific rate at which the couplings go to zero when the distance in moduli space $\Delta$ goes to infinity is constrained further \cite{Kaufmann:2024gqo}, as expected in \cite{Etheredge:2022opl,Agmon:2022thq}; for example, in 1-parameter infinite distance limits of the form \eqref{eq:rel1},
\begin{equation}
    \mathfrak{q}_{\rm min}^2 \sim e^{- \alpha \Delta} \qquad {\rm as} \quad \Delta \to \infty
\end{equation} 
with $\alpha = \sqrt{\frac{4}{3}}$, signalling a decompactification from 5d to 6d, while in limits of type \eqref{eq:rel2}, $\alpha = \frac{1}{\sqrt{3}}$ as expected for an emergent string limit. 

We also note that the analysis of~\cite{Kaufmann:2024gqo} implicitly assumed the existence of a simple normal crossing compactification $\overline{M}_n$ in order to parametrise all possible limits via a single parameter $\lambda\to\infty$. As discussed in Section~\ref{sec:SNC}, the existence of $\overline{M}_n$ is guaranteed for general PSR manifolds.

\subsection{Asymptotic volume growth}
Very recently, \cite{Gendler:2026icl} has analysed the volume growth of a PSR manifold $M_n$ which describes the classical K\"ahler moduli space of a Calabi--Yau threefold: On such $M_n$, the volume of a ball $B_R$ with radius $R$ on $M_n$ is bounded by 
\begin{equation} \label{eq-volumegrowth}
    {\rm Vol}(B_R) \precsim R^2 \,.
\end{equation}
In particular, PSR manifolds with a Calabi--Yau origin therefore obey the compactifiability criterion of \cite{Delgado:2024skw}, which was proposed, based on  finiteness arguments, as a general quantum gravity principle: The volume of moduli spaces of consistent quantum gravity theories should not grow faster than the volume of flat Euclidean space at infinity.

A key ingredient in obtaining the result \eqref{eq-volumegrowth} is the asymptotic behaviour of moduli space realising the dichotomy between either decompactification limits from 5d to 6d or emergent string limits \cite{Lee:2019oct} (see also \cite{Corvilain:2018lgw}). The results of the present work together with \cite{Kaufmann:2024gqo} imply that this classification applies to any PSR manifold irrespective of a Calabi--Yau origin. However, before (wrongly) concluding that \eqref{eq-volumegrowth} holds for arbitrary PSR manifolds, note that an underlying assumption behind \eqref{eq-volumegrowth} is that the K\"ahler cone (which in general is a subcone of the index cone $U_n$) is finitely generated \cite{Gendler:2026icl}, i.e. it can be covered by finitely many K\"ahler subcones as defined in Section~\ref{sec:Kahler}. When this is not the case, the arguments leading to \eqref{eq-volumegrowth} break down unless an additional duality group effectively reduces the moduli space to a fundamental domain with a finitely generated K\"ahler cone. For PSR manifolds with a Calabi--Yau origin, the Kawamata--Morrison cone conjecture should guarantee the existence of such a fundamental domain, as pointed out in \cite{Delgado:2024skw,Gendler:2026icl}. For PSR manifolds without a Calabi--Yau origin, a corresponding mechanism is, in full generality, missing. Therefore, for general PSRs, the analysis of \cite{Gendler:2026icl} combined with \cite{Kaufmann:2024gqo} and the present paper only implies the following statement: \\
 
{\bf Asymptotic volume growth.} {\it The asymptotic volume growth of a general PSR manifold $M_n$ obeys the bound \eqref{eq-volumegrowth} whenever its index cone $U_n$ 
is finitely generated.} \\

In all other cases, the compactifiability criterion of \cite{Delgado:2024skw} is obeyed if there exists a duality symmetry which reduces the index cone to a finitely generated fundamental domain. The existence of a such a duality symmetry is therefore a necessary condition for the PSR manifold to describe the vector moduli multiplet space of a 5d ${\cal N}=1$ supergravity with a quantum gravity completion. We plan to return to this in future work.

\section{Relation to supergravity strings and comparison with projective special K\"ahler geometry}\label{sec:physics}

\subsection{Tension positivity and supergravity strings}\label{sec:strings}
Theorems~\ref{thm:positivity} and~\ref{thm:sugra-cone} have a clear physical interpretation in terms of half-BPS solutions of the vector sector of five-dimensional $\cN=1$ supergravities.  The relevant objects are BPS particles and BPS strings with the corresponding charge cones defined by the BPS bounds,
\begin{gather}
    \begin{split} \label{eq:BPSobjects}
        \cC_{\rm BPS}^p=\{q\in (\mathbb{R}^{n+1})^\vee\,\vert\, q_IX^I\geq0\}\,,\\
        \cC_{\rm BPS}^s=\{p\in\mathbb{R}^{n+1}\,\vert\, T_p(X)\geq0\}\,.
    \end{split}
\end{gather}
From this we can immediately see that the BPS string charge cone is given by the set $V_{\rm max}$ introduced in Theorem~\ref{thm:positivity},
\begin{equation}
    \cC_{\rm BPS}^s=V_{\rm max}\,.
\end{equation}
Of particular relevance is the special class of {\it supergravity strings}, introduced in~\cite{Katz:2020ewz}. These have the property that they never decouple from gravity. In particular, this means that the 't Hooft anomaly matrix on its worldsheet must have signature $(1,r)$ for $r \leq n$ and furthermore that their physical tension vanishes, if at all, only at infinite distance in moduli space. The 't Hooft anomaly polynomial of a supergravity string with charge $p$ coincides with the Hessian $\partial^2_p\cF$, and its positive eigenvalue is the level of the purely right-moving current algebra on the string associated to the graviphoton. By definition, string charges in $U_n$ therefore have the correct signature. Furthermore, the new result of the present paper is that by
Theorem~\ref{thm:sugra-cone} also the tension property holds for charges in the closure of the index cone $\overline{U}_n$. In fact, in the geodesically complete case, Theorem \ref{thm:positivity} implies that $V_{\rm max} = \overline{U}_n$ so that all BPS strings satisfy the above (necessary) conditions to qualify as supergravity strings. 
 
The original definition of \cite{Katz:2020ewz} characterises the cone ${\cal C}_{\rm SUGRA}$ of supergravity string charges as the cone dual to ${\mathcal C}^p_{\rm BPS}$. For theories with a geometric origin via M-theory on a Calabi--Yau threefold $Y$, ${\mathcal C}^p_{\rm BPS}$ is the Mori cone of $Y$ and its dual is the K\"ahler cone. The supergravity data encoded in the defining polynomial ${\cal F}$ of the PSR manifold alone do not uniquely determine the K\"ahler cone, which in the case of Calabi--Yau requires detailed knowledge of the cone of effective curves. At the same time, the above discussion shows that the cone of string charges satisfying the two characteristic properties of gravitationally coupled strings (signature of the anomaly polynomial and vanishing tension only at infinite distance) includes the index cone, which in general is larger than the K\"ahler cone. While on PSR manifolds without a geometric origin this suggests defining the supergravity string cone to be the index cone $U_n$, the precise relation between the two remains to be understood better. 

In a general supergravity theory, which, if any, of the BPS objects \eqref{eq:BPSobjects} exist as {\it physical} objects is yet additional information beyond the effective action. According to the completeneness hypothesis \cite{Polchinski:2003bq}, in a quantum gravity theory all charges should be populated by physical objects. A particular variant of this hypothesis is that along every ray of charges at least one BPS object should exist in a gravitational theory with a consistent UV completion. The statements A.1, A.2 and A.3 follow from this hypothesis and from the physical properties of supergravity strings as given in \cite{Katz:2020ewz,Kaufmann:2024gqo}. 
More precisely, it suffices to assume the existence of physical BPS strings with tension vanishing only at infinite distance (A.1 \& A.2) and Lorentzian signature anomaly polynomial (A.3) for a charge vector along any ray in the index cone $U_n$.\footnote{Note that \cite{Kaufmann:2024gqo} does not distinguish between the K\"ahler and index cone.}

If this were the whole story, this would leave open the possibility that A.1 - A.3  could be violated in certain supergravity theories, which then would not allow for a UV completion in which the completeness hypothesis holds. The conclusion of the present work is that this is not possible as A.1 - A.3 are guaranteed to be valid on arbitrary PSR manifolds.

\subsection{Comparison to projective special K\"ahler geometry and additional quantum gravity constraints} 
It is interesting to compare the results of this paper with the closely related setup of 4d $\cN=2$ supergravities and their projective special K\"ahler vector multiplet moduli spaces. The latter have been analysed recently in~\cite{Kaufmann:2026rcn} from a similar perspective, finding that the asymptotic behaviour of the gauge couplings is already determined, via the results of~\cite{complexVHS,complexVHS-multi}, by the existence of a real variation of Hodge structure \cite{Ferrara:1991np,Ceresole:1992su, Andrianopoli_1997,Cecotti:1989kn,Cecotti:2020rjq} for any such supergravity. On top of this, two additional necessary conditions for consistency with a UV completion within quantum gravity have been formulated~\cite{Kaufmann:2026rcn}: The first condition concerns the existence of the tower of states implied by the Distance and Emergent String Conjecture and carries over to the 5d setting: Absence of global symmetries and other quantum gravity principles~\cite{Banks:2010zn} require integrality of all 1- and 2-form charge vectors and hence an integral structure underlying the corresponding charge cones defined in~\eqref{eq:BPSobjects}. The second condition demands the existence of a compactification of moduli space in which all boundary components with an intersection at infinite distance have to be at (simple) normal crossing. The argument given in~\cite{Kaufmann:2026rcn} is gravitational in nature; it does therefore not apply to the finite distance boundaries which do not intersect any infinite distance boundary. The situation is different in projective special real geometry as remarked in Section~\ref{sec:SNC}. In this case, a simple normal crossing compactification exists automatically, including all finite distance boundaries. Given that these boundaries are associated with strongly coupled field theory sectors, it would be interesting to better understand the physical reason for them to be at normal crossing. 

Finally, for 5d ${\cal N}=1$ supergravities, \cite{Kaufmann:2024gqo} has identified constraints on some of the higher derivative corrections which are imposed by the emergence of a fundamental string in tensor limits of the form \eqref{eq:rel2}, as demanded by the Emergent String Conjecture. In the spirit of the present findings, it would be interesting to understand whether these constraints follow also from weaker assumptions on the quantum theory, see e.g.~\cite{Cheng:2025ikd} for additional constraints imposed by well-definedness of the partition function.\\

{\bf Acknowledgements.}
We thank Muldrow Etheredge, Giacomo Maggiorotti, Luca Martucci, Ruben Minasian, Stefano Lanza, Jeroen Monnee and Max Wiesner for useful discussions, and Stefano Lanza, Jeroen Monnee and Max Wiesner for collaboration on related matters. This work is supported in part by Deutsche Forschungsgemeinschaft under Germany’s Excellence Strategy EXC 2121 Quantum Universe 390833306, by Deutsche Forschungsgemeinschaft through a German-Israeli Project Cooperation (DIP) grant “Holography and the Swampland” and by Deutsche Forschungsgemeinschaft through the Collaborative Research Center 1624 “Higher Structures, Moduli Spaces and Integrability.” 

\appendix 

\bibliography{papers}

\begin{thebibliography}{45}%
\makeatletter
\providecommand \@ifxundefined [1]{%
 \@ifx{#1\undefined}
}%
\providecommand \@ifnum [1]{%
 \ifnum #1\expandafter \@firstoftwo
 \else \expandafter \@secondoftwo
 \fi
}%
\providecommand \@ifx [1]{%
 \ifx #1\expandafter \@firstoftwo
 \else \expandafter \@secondoftwo
 \fi
}%
\providecommand \natexlab [1]{#1}%
\providecommand \enquote  [1]{``#1''}%
\providecommand \bibnamefont  [1]{#1}%
\providecommand \bibfnamefont [1]{#1}%
\providecommand \citenamefont [1]{#1}%
\providecommand \href@noop [0]{\@secondoftwo}%
\providecommand \href [0]{\begingroup \@sanitize@url \@href}%
\providecommand \@href[1]{\@@startlink{#1}\@@href}%
\providecommand \@@href[1]{\endgroup#1\@@endlink}%
\providecommand \@sanitize@url [0]{\catcode `\\12\catcode `\$12\catcode
  `\&12\catcode `\#12\catcode `\^12\catcode `\_12\catcode `\%12\relax}%
\providecommand \@@startlink[1]{}%
\providecommand \@@endlink[0]{}%
\providecommand \url  [0]{\begingroup\@sanitize@url \@url }%
\providecommand \@url [1]{\endgroup\@href {#1}{\urlprefix }}%
\providecommand \urlprefix  [0]{URL }%
\providecommand \Eprint [0]{\href }%
\providecommand \doibase [0]{https://doi.org/}%
\providecommand \selectlanguage [0]{\@gobble}%
\providecommand \bibinfo  [0]{\@secondoftwo}%
\providecommand \bibfield  [0]{\@secondoftwo}%
\providecommand \translation [1]{[#1]}%
\providecommand \BibitemOpen [0]{}%
\providecommand \bibitemStop [0]{}%
\providecommand \bibitemNoStop [0]{.\EOS\space}%
\providecommand \EOS [0]{\spacefactor3000\relax}%
\providecommand \BibitemShut  [1]{\csname bibitem#1\endcsname}%
\let\auto@bib@innerbib\@empty
\bibitem [{\citenamefont {Gunaydin}\ \emph {et~al.}(1984)\citenamefont
  {Gunaydin}, \citenamefont {Sierra},\ and\ \citenamefont
  {Townsend}}]{Gunaydin:1983bi}%
  \BibitemOpen
  \bibfield  {author} {\bibinfo {author} {\bibfnamefont {M.}~\bibnamefont
  {Gunaydin}}, \bibinfo {author} {\bibfnamefont {G.}~\bibnamefont {Sierra}},\
  and\ \bibinfo {author} {\bibfnamefont {P.~K.}\ \bibnamefont {Townsend}},\
  }\bibfield  {title} {\bibinfo {title} {{The Geometry of N=2 Maxwell-Einstein
  Supergravity and Jordan Algebras}},\ }\href
  {https://doi.org/10.1016/0550-3213(84)90142-1} {\bibfield  {journal}
  {\bibinfo  {journal} {Nucl. Phys. B}\ }\textbf {\bibinfo {volume} {242}},\
  \bibinfo {pages} {244} (\bibinfo {year} {1984})}\BibitemShut {NoStop}%
\bibitem [{\citenamefont {Vafa}(2005)}]{Vafa:2005ui}%
  \BibitemOpen
  \bibfield  {author} {\bibinfo {author} {\bibfnamefont {C.}~\bibnamefont
  {Vafa}},\ }\bibfield  {title} {\bibinfo {title} {{The String landscape and
  the swampland}},\ }\href@noop {} {\  (\bibinfo {year} {2005})},\ \Eprint
  {https://arxiv.org/abs/hep-th/0509212} {arXiv:hep-th/0509212 [hep-th]}
  \BibitemShut {NoStop}%
\bibitem [{\citenamefont {Palti}(2019)}]{Palti:2019pca}%
  \BibitemOpen
  \bibfield  {author} {\bibinfo {author} {\bibfnamefont {E.}~\bibnamefont
  {Palti}},\ }\bibfield  {title} {\bibinfo {title} {{The Swampland:
  Introduction and Review}},\ }\href {https://doi.org/10.1002/prop.201900037}
  {\bibfield  {journal} {\bibinfo  {journal} {Fortsch. Phys.}\ }\textbf
  {\bibinfo {volume} {67}},\ \bibinfo {pages} {1900037} (\bibinfo {year}
  {2019})},\ \Eprint {https://arxiv.org/abs/1903.06239} {arXiv:1903.06239
  [hep-th]} \BibitemShut {NoStop}%
\bibitem [{\citenamefont {Agmon}\ \emph {et~al.}(2022)\citenamefont {Agmon},
  \citenamefont {Bedroya}, \citenamefont {Kang},\ and\ \citenamefont
  {Vafa}}]{Agmon:2022thq}%
  \BibitemOpen
  \bibfield  {author} {\bibinfo {author} {\bibfnamefont {N.~B.}\ \bibnamefont
  {Agmon}}, \bibinfo {author} {\bibfnamefont {A.}~\bibnamefont {Bedroya}},
  \bibinfo {author} {\bibfnamefont {M.~J.}\ \bibnamefont {Kang}},\ and\
  \bibinfo {author} {\bibfnamefont {C.}~\bibnamefont {Vafa}},\ }\bibfield
  {title} {\bibinfo {title} {{Lectures on the string landscape and the
  Swampland}},\ }\href@noop {} {\  (\bibinfo {year} {2022})},\ \Eprint
  {https://arxiv.org/abs/2212.06187} {arXiv:2212.06187 [hep-th]} \BibitemShut
  {NoStop}%
\bibitem [{\citenamefont {Gra\~na}\ and\ \citenamefont
  {Herr\'aez}(2021)}]{Grana:2021zvf}%
  \BibitemOpen
  \bibfield  {author} {\bibinfo {author} {\bibfnamefont {M.}~\bibnamefont
  {Gra\~na}}\ and\ \bibinfo {author} {\bibfnamefont {A.}~\bibnamefont
  {Herr\'aez}},\ }\bibfield  {title} {\bibinfo {title} {{The Swampland
  Conjectures: A Bridge from Quantum Gravity to Particle Physics}},\ }\href
  {https://doi.org/10.3390/universe7080273} {\bibfield  {journal} {\bibinfo
  {journal} {Universe}\ }\textbf {\bibinfo {volume} {7}},\ \bibinfo {pages}
  {273} (\bibinfo {year} {2021})},\ \Eprint {https://arxiv.org/abs/2107.00087}
  {arXiv:2107.00087 [hep-th]} \BibitemShut {NoStop}%
\bibitem [{\citenamefont {van Beest}\ \emph {et~al.}(2022)\citenamefont {van
  Beest}, \citenamefont {Calder\'on-Infante}, \citenamefont {Mirfendereski},\
  and\ \citenamefont {Valenzuela}}]{vanBeest:2021lhn}%
  \BibitemOpen
  \bibfield  {author} {\bibinfo {author} {\bibfnamefont {M.}~\bibnamefont {van
  Beest}}, \bibinfo {author} {\bibfnamefont {J.}~\bibnamefont
  {Calder\'on-Infante}}, \bibinfo {author} {\bibfnamefont {D.}~\bibnamefont
  {Mirfendereski}},\ and\ \bibinfo {author} {\bibfnamefont {I.}~\bibnamefont
  {Valenzuela}},\ }\bibfield  {title} {\bibinfo {title} {{Lectures on the
  Swampland Program in String Compactifications}},\ }\href
  {https://doi.org/10.1016/j.physrep.2022.09.002} {\bibfield  {journal}
  {\bibinfo  {journal} {Phys. Rept.}\ }\textbf {\bibinfo {volume} {989}},\
  \bibinfo {pages} {1} (\bibinfo {year} {2022})},\ \Eprint
  {https://arxiv.org/abs/2102.01111} {arXiv:2102.01111 [hep-th]} \BibitemShut
  {NoStop}%
\bibitem [{\citenamefont {Ooguri}\ and\ \citenamefont
  {Vafa}(2007)}]{Ooguri:2006in}%
  \BibitemOpen
  \bibfield  {author} {\bibinfo {author} {\bibfnamefont {H.}~\bibnamefont
  {Ooguri}}\ and\ \bibinfo {author} {\bibfnamefont {C.}~\bibnamefont {Vafa}},\
  }\bibfield  {title} {\bibinfo {title} {{On the Geometry of the String
  Landscape and the Swampland}},\ }\href
  {https://doi.org/10.1016/j.nuclphysb.2006.10.033} {\bibfield  {journal}
  {\bibinfo  {journal} {Nucl. Phys.}\ }\textbf {\bibinfo {volume} {B766}},\
  \bibinfo {pages} {21} (\bibinfo {year} {2007})},\ \Eprint
  {https://arxiv.org/abs/hep-th/0605264} {arXiv:hep-th/0605264 [hep-th]}
  \BibitemShut {NoStop}%
\bibitem [{\citenamefont {Lee}\ \emph {et~al.}(2022)\citenamefont {Lee},
  \citenamefont {Lerche},\ and\ \citenamefont {Weigand}}]{Lee:2019oct}%
  \BibitemOpen
  \bibfield  {author} {\bibinfo {author} {\bibfnamefont {S.-J.}\ \bibnamefont
  {Lee}}, \bibinfo {author} {\bibfnamefont {W.}~\bibnamefont {Lerche}},\ and\
  \bibinfo {author} {\bibfnamefont {T.}~\bibnamefont {Weigand}},\ }\bibfield
  {title} {\bibinfo {title} {{Emergent strings from infinite distance
  limits}},\ }\href {https://doi.org/10.1007/JHEP02(2022)190} {\bibfield
  {journal} {\bibinfo  {journal} {JHEP}\ }\textbf {\bibinfo {volume} {02}},\
  \bibinfo {pages} {190}},\ \Eprint {https://arxiv.org/abs/1910.01135}
  {arXiv:1910.01135 [hep-th]} \BibitemShut {NoStop}%
\bibitem [{\citenamefont {Etheredge}\ \emph {et~al.}(2022)\citenamefont
  {Etheredge}, \citenamefont {Heidenreich}, \citenamefont {Kaya}, \citenamefont
  {Qiu},\ and\ \citenamefont {Rudelius}}]{Etheredge:2022opl}%
  \BibitemOpen
  \bibfield  {author} {\bibinfo {author} {\bibfnamefont {M.}~\bibnamefont
  {Etheredge}}, \bibinfo {author} {\bibfnamefont {B.}~\bibnamefont
  {Heidenreich}}, \bibinfo {author} {\bibfnamefont {S.}~\bibnamefont {Kaya}},
  \bibinfo {author} {\bibfnamefont {Y.}~\bibnamefont {Qiu}},\ and\ \bibinfo
  {author} {\bibfnamefont {T.}~\bibnamefont {Rudelius}},\ }\bibfield  {title}
  {\bibinfo {title} {{Sharpening the Distance Conjecture in diverse
  dimensions}},\ }\href {https://doi.org/10.1007/JHEP12(2022)114} {\bibfield
  {journal} {\bibinfo  {journal} {JHEP}\ }\textbf {\bibinfo {volume} {12}},\
  \bibinfo {pages} {114}},\ \Eprint {https://arxiv.org/abs/2206.04063}
  {arXiv:2206.04063 [hep-th]} \BibitemShut {NoStop}%
\bibitem [{\citenamefont {Castellano}\ \emph
  {et~al.}(2024{\natexlab{a}})\citenamefont {Castellano}, \citenamefont
  {Ruiz},\ and\ \citenamefont {Valenzuela}}]{Castellano:2023stg}%
  \BibitemOpen
  \bibfield  {author} {\bibinfo {author} {\bibfnamefont {A.}~\bibnamefont
  {Castellano}}, \bibinfo {author} {\bibfnamefont {I.}~\bibnamefont {Ruiz}},\
  and\ \bibinfo {author} {\bibfnamefont {I.}~\bibnamefont {Valenzuela}},\
  }\bibfield  {title} {\bibinfo {title} {{Universal Pattern in Quantum Gravity
  at Infinite Distance}},\ }\href
  {https://doi.org/10.1103/PhysRevLett.132.181601} {\bibfield  {journal}
  {\bibinfo  {journal} {Phys. Rev. Lett.}\ }\textbf {\bibinfo {volume} {132}},\
  \bibinfo {pages} {181601} (\bibinfo {year} {2024}{\natexlab{a}})},\ \Eprint
  {https://arxiv.org/abs/2311.01501} {arXiv:2311.01501 [hep-th]} \BibitemShut
  {NoStop}%
\bibitem [{\citenamefont {Castellano}\ \emph
  {et~al.}(2024{\natexlab{b}})\citenamefont {Castellano}, \citenamefont
  {Ruiz},\ and\ \citenamefont {Valenzuela}}]{Castellano:2023jjt}%
  \BibitemOpen
  \bibfield  {author} {\bibinfo {author} {\bibfnamefont {A.}~\bibnamefont
  {Castellano}}, \bibinfo {author} {\bibfnamefont {I.}~\bibnamefont {Ruiz}},\
  and\ \bibinfo {author} {\bibfnamefont {I.}~\bibnamefont {Valenzuela}},\
  }\bibfield  {title} {\bibinfo {title} {{Stringy evidence for a universal
  pattern at infinite distance}},\ }\href
  {https://doi.org/10.1007/JHEP06(2024)037} {\bibfield  {journal} {\bibinfo
  {journal} {JHEP}\ }\textbf {\bibinfo {volume} {06}},\ \bibinfo {pages}
  {037}},\ \Eprint {https://arxiv.org/abs/2311.01536} {arXiv:2311.01536
  [hep-th]} \BibitemShut {NoStop}%
\bibitem [{\citenamefont {Etheredge}\ \emph {et~al.}(2025)\citenamefont
  {Etheredge}, \citenamefont {Heidenreich}, \citenamefont {Rudelius},
  \citenamefont {Ruiz},\ and\ \citenamefont {Valenzuela}}]{Etheredge:2024tok}%
  \BibitemOpen
  \bibfield  {author} {\bibinfo {author} {\bibfnamefont {M.}~\bibnamefont
  {Etheredge}}, \bibinfo {author} {\bibfnamefont {B.}~\bibnamefont
  {Heidenreich}}, \bibinfo {author} {\bibfnamefont {T.}~\bibnamefont
  {Rudelius}}, \bibinfo {author} {\bibfnamefont {I.}~\bibnamefont {Ruiz}},\
  and\ \bibinfo {author} {\bibfnamefont {I.}~\bibnamefont {Valenzuela}},\
  }\bibfield  {title} {\bibinfo {title} {{Taxonomy of infinite distance
  limits}},\ }\href {https://doi.org/10.1007/JHEP03(2025)213} {\bibfield
  {journal} {\bibinfo  {journal} {JHEP}\ }\textbf {\bibinfo {volume} {03}},\
  \bibinfo {pages} {213}},\ \Eprint {https://arxiv.org/abs/2405.20332}
  {arXiv:2405.20332 [hep-th]} \BibitemShut {NoStop}%
\bibitem [{\citenamefont {Baines}\ \emph {et~al.}(2025)\citenamefont {Baines},
  \citenamefont {Collazuol}, \citenamefont {Fraiman}, \citenamefont
  {Gra{\~n}a},\ and\ \citenamefont {Waldram}}]{Baines:2025upi}%
  \BibitemOpen
  \bibfield  {author} {\bibinfo {author} {\bibfnamefont {S.}~\bibnamefont
  {Baines}}, \bibinfo {author} {\bibfnamefont {V.}~\bibnamefont {Collazuol}},
  \bibinfo {author} {\bibfnamefont {B.}~\bibnamefont {Fraiman}}, \bibinfo
  {author} {\bibfnamefont {M.}~\bibnamefont {Gra{\~n}a}},\ and\ \bibinfo
  {author} {\bibfnamefont {D.}~\bibnamefont {Waldram}},\ }\bibfield  {title}
  {\bibinfo {title} {{The Boundary of Symmetric Moduli Spaces and the Swampland
  Distance Conjecture}},\ }\href@noop {} {\  (\bibinfo {year} {2025})},\
  \Eprint {https://arxiv.org/abs/2508.18401} {arXiv:2508.18401 [hep-th]}
  \BibitemShut {NoStop}%
\bibitem [{\citenamefont {Baines}\ \emph {et~al.}(2026)\citenamefont {Baines},
  \citenamefont {Collazuol}, \citenamefont {Fraiman}, \citenamefont
  {Gra{\~n}a},\ and\ \citenamefont {Waldram}}]{Baines:2026aug}%
  \BibitemOpen
  \bibfield  {author} {\bibinfo {author} {\bibfnamefont {S.}~\bibnamefont
  {Baines}}, \bibinfo {author} {\bibfnamefont {V.}~\bibnamefont {Collazuol}},
  \bibinfo {author} {\bibfnamefont {B.}~\bibnamefont {Fraiman}}, \bibinfo
  {author} {\bibfnamefont {M.}~\bibnamefont {Gra{\~n}a}},\ and\ \bibinfo
  {author} {\bibfnamefont {D.}~\bibnamefont {Waldram}},\ }\bibfield  {title}
  {\bibinfo {title} {{EFTs with Symmetric Moduli Spaces: the Landscape and the
  Swampland}},\ }\href@noop {} {\  (\bibinfo {year} {2026})},\ \Eprint
  {https://arxiv.org/abs/2605.26212} {arXiv:2605.26212 [hep-th]} \BibitemShut
  {NoStop}%
\bibitem [{\citenamefont {Grieco}\ \emph {et~al.}(2026)\citenamefont {Grieco},
  \citenamefont {Ruiz},\ and\ \citenamefont {Valenzuela}}]{Grieco:2026yip}%
  \BibitemOpen
  \bibfield  {author} {\bibinfo {author} {\bibfnamefont {A.}~\bibnamefont
  {Grieco}}, \bibinfo {author} {\bibfnamefont {I.}~\bibnamefont {Ruiz}},\ and\
  \bibinfo {author} {\bibfnamefont {I.}~\bibnamefont {Valenzuela}},\ }\bibfield
   {title} {\bibinfo {title} {{EFT (String) Tower Building}},\ }\href@noop {}
  {\  (\bibinfo {year} {2026})},\ \Eprint {https://arxiv.org/abs/2607.21700}
  {arXiv:2607.21700 [hep-th]} \BibitemShut {NoStop}%
\bibitem [{\citenamefont {Aoufia}\ \emph {et~al.}(2026)\citenamefont {Aoufia},
  \citenamefont {Etheredge}, \citenamefont {Fraiman}, \citenamefont {Raman},\
  and\ \citenamefont {Stewart}}]{Aoufia:2026ztl}%
  \BibitemOpen
  \bibfield  {author} {\bibinfo {author} {\bibfnamefont {C.}~\bibnamefont
  {Aoufia}}, \bibinfo {author} {\bibfnamefont {M.}~\bibnamefont {Etheredge}},
  \bibinfo {author} {\bibfnamefont {B.}~\bibnamefont {Fraiman}}, \bibinfo
  {author} {\bibfnamefont {S.}~\bibnamefont {Raman}},\ and\ \bibinfo {author}
  {\bibfnamefont {A.}~\bibnamefont {Stewart}},\ }\bibfield  {title} {\bibinfo
  {title} {{Moduli-Space Laplacians, Asymptotic Geometry, and the Emergent
  String Conjecture}},\ }\href@noop {} {\  (\bibinfo {year} {2026})},\ \Eprint
  {https://arxiv.org/abs/2607.20603} {arXiv:2607.20603 [hep-th]} \BibitemShut
  {NoStop}%
\bibitem [{\citenamefont {Etheredge}\ \emph {et~al.}(2026)\citenamefont
  {Etheredge}, \citenamefont {Herr{\'a}ez}, \citenamefont {L{\"u}st},\ and\
  \citenamefont {Melotti}}]{Etheredge:2026jun}%
  \BibitemOpen
  \bibfield  {author} {\bibinfo {author} {\bibfnamefont {M.}~\bibnamefont
  {Etheredge}}, \bibinfo {author} {\bibfnamefont {A.}~\bibnamefont
  {Herr{\'a}ez}}, \bibinfo {author} {\bibfnamefont {D.}~\bibnamefont
  {L{\"u}st}},\ and\ \bibinfo {author} {\bibfnamefont {L.}~\bibnamefont
  {Melotti}},\ }\bibfield  {title} {\bibinfo {title} {{Integral Scaling for EFT
  Strings from the Bottom-Up}},\ }\href@noop {} {\  (\bibinfo {year} {2026})},\
  \Eprint {https://arxiv.org/abs/2607.22519} {arXiv:2607.22519 [hep-th]}
  \BibitemShut {NoStop}%
\bibitem [{\citenamefont {Kaufmann}\ \emph {et~al.}(2025)\citenamefont
  {Kaufmann}, \citenamefont {Lanza},\ and\ \citenamefont
  {Weigand}}]{Kaufmann:2024gqo}%
  \BibitemOpen
  \bibfield  {author} {\bibinfo {author} {\bibfnamefont {L.}~\bibnamefont
  {Kaufmann}}, \bibinfo {author} {\bibfnamefont {S.}~\bibnamefont {Lanza}},\
  and\ \bibinfo {author} {\bibfnamefont {T.}~\bibnamefont {Weigand}},\
  }\bibfield  {title} {\bibinfo {title} {{Asymptotics of 5d supergravity
  theories and the emergent string conjecture}},\ }\href
  {https://doi.org/10.1007/JHEP06(2025)230} {\bibfield  {journal} {\bibinfo
  {journal} {JHEP}\ }\textbf {\bibinfo {volume} {06}},\ \bibinfo {pages}
  {230}},\ \Eprint {https://arxiv.org/abs/2412.12251} {arXiv:2412.12251
  [hep-th]} \BibitemShut {NoStop}%
\bibitem [{\citenamefont {Katz}\ \emph {et~al.}(2020)\citenamefont {Katz},
  \citenamefont {Kim}, \citenamefont {Tarazi},\ and\ \citenamefont
  {Vafa}}]{Katz:2020ewz}%
  \BibitemOpen
  \bibfield  {author} {\bibinfo {author} {\bibfnamefont {S.}~\bibnamefont
  {Katz}}, \bibinfo {author} {\bibfnamefont {H.-C.}\ \bibnamefont {Kim}},
  \bibinfo {author} {\bibfnamefont {H.-C.}\ \bibnamefont {Tarazi}},\ and\
  \bibinfo {author} {\bibfnamefont {C.}~\bibnamefont {Vafa}},\ }\bibfield
  {title} {\bibinfo {title} {{Swampland Constraints on 5d $\mathcal{N}=1$
  Supergravity}},\ }\href {https://doi.org/10.1007/JHEP07(2020)080} {\bibfield
  {journal} {\bibinfo  {journal} {JHEP}\ }\textbf {\bibinfo {volume} {07}},\
  \bibinfo {pages} {080}},\ \Eprint {https://arxiv.org/abs/2004.14401}
  {arXiv:2004.14401 [hep-th]} \BibitemShut {NoStop}%
\bibitem [{\citenamefont {Kim}\ and\ \citenamefont {Vafa}(2024)}]{Kim:2024tdh}%
  \BibitemOpen
  \bibfield  {author} {\bibinfo {author} {\bibfnamefont {H.-C.}\ \bibnamefont
  {Kim}}\ and\ \bibinfo {author} {\bibfnamefont {C.}~\bibnamefont {Vafa}},\
  }\bibfield  {title} {\bibinfo {title} {{Exploring new constraints on
  K{\"a}hler moduli space of 6d $ \mathcal{N} $ = 1 supergravity}},\ }\href
  {https://doi.org/10.1007/JHEP10(2024)217} {\bibfield  {journal} {\bibinfo
  {journal} {JHEP}\ }\textbf {\bibinfo {volume} {10}},\ \bibinfo {pages}
  {217}},\ \Eprint {https://arxiv.org/abs/2406.06704} {arXiv:2406.06704
  [hep-th]} \BibitemShut {NoStop}%
\bibitem [{\citenamefont {Polchinski}(2004)}]{Polchinski:2003bq}%
  \BibitemOpen
  \bibfield  {author} {\bibinfo {author} {\bibfnamefont {J.}~\bibnamefont
  {Polchinski}},\ }\bibfield  {title} {\bibinfo {title} {{Monopoles, duality,
  and string theory}},\ }\href {https://doi.org/10.1142/S0217751X0401866X}
  {\bibfield  {journal} {\bibinfo  {journal} {Int. J. Mod. Phys. A}\ }\textbf
  {\bibinfo {volume} {19S1}},\ \bibinfo {pages} {145} (\bibinfo {year}
  {2004})},\ \Eprint {https://arxiv.org/abs/hep-th/0304042}
  {arXiv:hep-th/0304042} \BibitemShut {NoStop}%
\bibitem [{\citenamefont {Cort\'es}\ \emph {et~al.}()\citenamefont {Cort\'es},
  \citenamefont {Kaufmann}, \citenamefont {Lindemann},\ and\ \citenamefont
  {Weigand}}]{david-vicente-math}%
  \BibitemOpen
  \bibfield  {author} {\bibinfo {author} {\bibfnamefont {V.}~\bibnamefont
  {Cort\'es}}, \bibinfo {author} {\bibfnamefont {L.}~\bibnamefont {Kaufmann}},
  \bibinfo {author} {\bibfnamefont {D.}~\bibnamefont {Lindemann}},\ and\
  \bibinfo {author} {\bibfnamefont {T.}~\bibnamefont {Weigand}},\ }\bibfield
  {title} {\bibinfo {title} {Non-negativity of the tension of projective
  special real manifolds},\ }\href@noop {} {\bibinfo  {journal} {to appear}\
  }\BibitemShut {NoStop}%
\bibitem [{\citenamefont {Gendler}\ \emph {et~al.}(2026)\citenamefont
  {Gendler}, \citenamefont {van~de Heisteeg},\ and\ \citenamefont
  {Wu}}]{Gendler:2026icl}%
  \BibitemOpen
\bibfield  {journal} {  }\bibfield  {author} {\bibinfo {author} {\bibfnamefont
  {N.}~\bibnamefont {Gendler}}, \bibinfo {author} {\bibfnamefont
  {D.}~\bibnamefont {van~de Heisteeg}},\ and\ \bibinfo {author} {\bibfnamefont
  {D.~H.}\ \bibnamefont {Wu}},\ }\bibfield  {title} {\bibinfo {title} {{Bounds
  on the Asymptotic Growth of Field Spaces}},\ }\href@noop {} {\  (\bibinfo
  {year} {2026})},\ \Eprint {https://arxiv.org/abs/2612.13855}
  {arXiv:2612.13855 [hep-th]} \BibitemShut {NoStop}%
\bibitem [{\citenamefont {Wilson}(2004)}]{Wilson:2003vb}%
  \BibitemOpen
  \bibfield  {author} {\bibinfo {author} {\bibfnamefont {P.~M.~H.}\
  \bibnamefont {Wilson}},\ }\bibfield  {title} {\bibinfo {title} {Sectional
  curvatures of {K{\"a}hler} moduli},\ }\href
  {https://doi.org/10.1007/s00208-004-0563-9} {\bibfield  {journal} {\bibinfo
  {journal} {Math. Ann.}\ }\textbf {\bibinfo {volume} {330}},\ \bibinfo {pages}
  {631} (\bibinfo {year} {2004})},\ \Eprint
  {https://arxiv.org/abs/math/0307260} {arXiv:math/0307260} \BibitemShut
  {NoStop}%
\bibitem [{\citenamefont {Rudelius}(2024)}]{Rudelius:2023odg}%
  \BibitemOpen
  \bibfield  {author} {\bibinfo {author} {\bibfnamefont {T.}~\bibnamefont
  {Rudelius}},\ }\bibfield  {title} {\bibinfo {title} {{Gopakumar-Vafa
  invariants and the Emergent String Conjecture}},\ }\href
  {https://doi.org/10.1007/JHEP03(2024)061} {\bibfield  {journal} {\bibinfo
  {journal} {JHEP}\ }\textbf {\bibinfo {volume} {03}},\ \bibinfo {pages}
  {061}},\ \Eprint {https://arxiv.org/abs/2309.10024} {arXiv:2309.10024
  [hep-th]} \BibitemShut {NoStop}%
\bibitem [{\citenamefont {Cort\'es}\ \emph {et~al.}(2016)\citenamefont
  {Cort\'es}, \citenamefont {Nardmann},\ and\ \citenamefont
  {Suhr}}]{Cortes:2014cns}%
  \BibitemOpen
  \bibfield  {author} {\bibinfo {author} {\bibfnamefont {V.}~\bibnamefont
  {Cort\'es}}, \bibinfo {author} {\bibfnamefont {M.}~\bibnamefont {Nardmann}},\
  and\ \bibinfo {author} {\bibfnamefont {S.}~\bibnamefont {Suhr}},\ }\bibfield
  {title} {\bibinfo {title} {Completeness of hyperbolic centroaffine
  hypersurfaces},\ }\bibfield  {journal} {\bibinfo  {journal} {Commun. Anal.
  Geom.}\ }\textbf {\bibinfo {volume} {24}},\ \href
  {https://doi.org/10.4310/CAG.2016.v24.n1.a3} {10.4310/CAG.2016.v24.n1.a3}
  (\bibinfo {year} {2016}),\ \Eprint {https://arxiv.org/abs/1407.3251}
  {arXiv:1407.3251} \BibitemShut {NoStop}%
\bibitem [{\citenamefont {Heidenreich}\ and\ \citenamefont
  {Rudelius}(2021)}]{Heidenreich:2020ptx}%
  \BibitemOpen
  \bibfield  {author} {\bibinfo {author} {\bibfnamefont {B.}~\bibnamefont
  {Heidenreich}}\ and\ \bibinfo {author} {\bibfnamefont {T.}~\bibnamefont
  {Rudelius}},\ }\bibfield  {title} {\bibinfo {title} {{Infinite distance and
  zero gauge coupling in 5D supergravity}},\ }\href
  {https://doi.org/10.1103/PhysRevD.104.106016} {\bibfield  {journal} {\bibinfo
   {journal} {Phys. Rev. D}\ }\textbf {\bibinfo {volume} {104}},\ \bibinfo
  {pages} {106016} (\bibinfo {year} {2021})},\ \Eprint
  {https://arxiv.org/abs/2007.07892} {arXiv:2007.07892 [hep-th]} \BibitemShut
  {NoStop}%
\bibitem [{\citenamefont {Lindemann}(2023)}]{Lindemann:2019afz}%
  \BibitemOpen
  \bibfield  {author} {\bibinfo {author} {\bibfnamefont {D.}~\bibnamefont
  {Lindemann}},\ }\bibfield  {title} {\bibinfo {title} {{Properties of the
  moduli set of complete connected projective special real manifolds}},\ }\href
  {https://doi.org/10.1007/s00209-022-03184-4} {\bibfield  {journal} {\bibinfo
  {journal} {Math. Z.}\ }\textbf {\bibinfo {volume} {303}},\ \bibinfo {pages}
  {37} (\bibinfo {year} {2023})},\ \Eprint {https://arxiv.org/abs/1907.06791}
  {arXiv:1907.06791 [math.DG]} \BibitemShut {NoStop}%
\bibitem [{\citenamefont {Cortes}\ \emph {et~al.}(2012)\citenamefont {Cortes},
  \citenamefont {Mohaupt},\ and\ \citenamefont {Xu}}]{Cortes:2011aj}%
  \BibitemOpen
  \bibfield  {author} {\bibinfo {author} {\bibfnamefont {V.}~\bibnamefont
  {Cortes}}, \bibinfo {author} {\bibfnamefont {T.}~\bibnamefont {Mohaupt}},\
  and\ \bibinfo {author} {\bibfnamefont {H.}~\bibnamefont {Xu}},\ }\bibfield
  {title} {\bibinfo {title} {{Completeness in supergravity constructions}},\
  }\href {https://doi.org/10.1007/s00220-012-1443-x} {\bibfield  {journal}
  {\bibinfo  {journal} {Commun. Math. Phys.}\ }\textbf {\bibinfo {volume}
  {311}},\ \bibinfo {pages} {191} (\bibinfo {year} {2012})},\ \Eprint
  {https://arxiv.org/abs/1101.5103} {arXiv:1101.5103 [hep-th]} \BibitemShut
  {NoStop}%
\bibitem [{\citenamefont {Kaufmann}\ and\ \citenamefont
  {Weigand}(2026)}]{Kaufmann:2026rcn}%
  \BibitemOpen
  \bibfield  {author} {\bibinfo {author} {\bibfnamefont {L.}~\bibnamefont
  {Kaufmann}}\ and\ \bibinfo {author} {\bibfnamefont {T.}~\bibnamefont
  {Weigand}},\ }\bibfield  {title} {\bibinfo {title} {{Quantum Gravity
  Principles for 4d $\mathcal{N}=2$ Supergravity Theories and Asymptotic Hodge
  Theory}},\ }\href@noop {} {\  (\bibinfo {year} {2026})},\ \Eprint
  {https://arxiv.org/abs/2609.38307} {arXiv:2609.38307 [hep-th]} \BibitemShut
  {NoStop}%
\bibitem [{\citenamefont {Malgrange}(1966)}]{Malgrange1966}%
  \BibitemOpen
  \bibfield  {author} {\bibinfo {author} {\bibfnamefont {B.}~\bibnamefont
  {Malgrange}},\ }\bibfield  {title} {\bibinfo {title} {Ideals of
  differentiable functions},\ }\href
  {https://mathweb.tifr.res.in/Documents/Publications/Studies/SM_03-Ideals-of-Differentiable-Functions.pdf}
  {\ \bibinfo {series} {Tata Institute of Fundamental Research Studies in
  Mathematics} (\bibinfo {year} {1966})}\BibitemShut {NoStop}%
\bibitem [{\citenamefont {Bochnak}\ \emph {et~al.}(1998)\citenamefont
  {Bochnak}, \citenamefont {Coste},\ and\ \citenamefont {Roy}}]{rag}%
  \BibitemOpen
  \bibfield  {author} {\bibinfo {author} {\bibfnamefont {J.}~\bibnamefont
  {Bochnak}}, \bibinfo {author} {\bibfnamefont {M.}~\bibnamefont {Coste}},\
  and\ \bibinfo {author} {\bibfnamefont {M.-F.}\ \bibnamefont {Roy}},\
  }\href@noop {} {\emph {\bibinfo {title} {Real Algebraic Geometry}}}\
  (\bibinfo  {publisher} {Springer},\ \bibinfo {year} {1998})\BibitemShut
  {NoStop}%
\bibitem [{\citenamefont {Shiota}(1987)}]{shiota1987nash}%
  \BibitemOpen
  \bibfield  {author} {\bibinfo {author} {\bibfnamefont {M.}~\bibnamefont
  {Shiota}},\ }\href {https://books.google.de/books?id=c8oZAQAAIAAJ} {\emph
  {\bibinfo {title} {Nash Manifolds}}},\ Lecture Notes in Mathematics\
  (\bibinfo  {publisher} {Springer},\ \bibinfo {year} {1987})\BibitemShut
  {NoStop}%
\bibitem [{\citenamefont {Shiota}(1986)}]{Shiota1986}%
  \BibitemOpen
  \bibfield  {author} {\bibinfo {author} {\bibfnamefont {M.}~\bibnamefont
  {Shiota}},\ }\bibfield  {title} {\bibinfo {title} {Nash manifolds},\ }\href
  {http://eudml.org/doc/273905} {\bibfield  {journal} {\bibinfo  {journal}
  {Publications mathématiques et informatique de Rennes}\ }\textbf {\bibinfo
  {volume} {1986}},\ \bibinfo {pages} {1} (\bibinfo {year} {1986})}\BibitemShut
  {NoStop}%
\bibitem [{\citenamefont {Delgado}\ \emph {et~al.}(2025)\citenamefont
  {Delgado}, \citenamefont {van~de Heisteeg}, \citenamefont {Raman},
  \citenamefont {Torres}, \citenamefont {Vafa},\ and\ \citenamefont
  {Xu}}]{Delgado:2024skw}%
  \BibitemOpen
  \bibfield  {author} {\bibinfo {author} {\bibfnamefont {M.}~\bibnamefont
  {Delgado}}, \bibinfo {author} {\bibfnamefont {D.}~\bibnamefont {van~de
  Heisteeg}}, \bibinfo {author} {\bibfnamefont {S.}~\bibnamefont {Raman}},
  \bibinfo {author} {\bibfnamefont {E.}~\bibnamefont {Torres}}, \bibinfo
  {author} {\bibfnamefont {C.}~\bibnamefont {Vafa}},\ and\ \bibinfo {author}
  {\bibfnamefont {K.}~\bibnamefont {Xu}},\ }\bibfield  {title} {\bibinfo
  {title} {{Finiteness and the emergence of dualities}},\ }\href
  {https://doi.org/10.21468/SciPostPhys.19.2.047} {\bibfield  {journal}
  {\bibinfo  {journal} {SciPost Phys.}\ }\textbf {\bibinfo {volume} {19}},\
  \bibinfo {pages} {047} (\bibinfo {year} {2025})},\ \Eprint
  {https://arxiv.org/abs/2412.03640} {arXiv:2412.03640 [hep-th]} \BibitemShut
  {NoStop}%
\bibitem [{\citenamefont {Corvilain}\ \emph {et~al.}(2019)\citenamefont
  {Corvilain}, \citenamefont {Grimm},\ and\ \citenamefont
  {Valenzuela}}]{Corvilain:2018lgw}%
  \BibitemOpen
  \bibfield  {author} {\bibinfo {author} {\bibfnamefont {P.}~\bibnamefont
  {Corvilain}}, \bibinfo {author} {\bibfnamefont {T.~W.}\ \bibnamefont
  {Grimm}},\ and\ \bibinfo {author} {\bibfnamefont {I.}~\bibnamefont
  {Valenzuela}},\ }\bibfield  {title} {\bibinfo {title} {{The Swampland
  Distance Conjecture for Kahler moduli}},\ }\href
  {https://doi.org/10.1007/JHEP08(2019)075} {\bibfield  {journal} {\bibinfo
  {journal} {JHEP}\ }\textbf {\bibinfo {volume} {08}},\ \bibinfo {pages}
  {075}},\ \Eprint {https://arxiv.org/abs/1812.07548} {arXiv:1812.07548
  [hep-th]} \BibitemShut {NoStop}%
\bibitem [{\citenamefont {Sabbah}\ and\ \citenamefont
  {Schnell}(2022)}]{complexVHS}%
  \BibitemOpen
  \bibfield  {author} {\bibinfo {author} {\bibfnamefont {C.}~\bibnamefont
  {Sabbah}}\ and\ \bibinfo {author} {\bibfnamefont {C.}~\bibnamefont
  {Schnell}},\ }\bibfield  {title} {\bibinfo {title} {Degenerating complex
  variations of hodge structure in dimension one},\ }\href
  {https://arxiv.org/abs/2206.08166} {\  (\bibinfo {year} {2022})},\ \Eprint
  {https://arxiv.org/abs/2206.08166} {arXiv:2206.08166 [math.AG]} \BibitemShut
  {NoStop}%
\bibitem [{\citenamefont {Sabbah}\ and\ \citenamefont
  {Schnell}()}]{complexVHS-multi}%
  \BibitemOpen
  \bibfield  {author} {\bibinfo {author} {\bibfnamefont {C.}~\bibnamefont
  {Sabbah}}\ and\ \bibinfo {author} {\bibfnamefont {C.}~\bibnamefont
  {Schnell}},\ }\href@noop {} {\bibinfo  {journal} {\enspace to appear}\
  }\BibitemShut {NoStop}%
\bibitem [{\citenamefont {Ferrara}\ and\ \citenamefont
  {Louis}(1992)}]{Ferrara:1991np}%
  \BibitemOpen
\bibfield  {journal} {  }\bibfield  {author} {\bibinfo {author} {\bibfnamefont
  {S.}~\bibnamefont {Ferrara}}\ and\ \bibinfo {author} {\bibfnamefont
  {J.}~\bibnamefont {Louis}},\ }\bibfield  {title} {\bibinfo {title} {{Flat
  holomorphic connections and Picard-Fuchs identities from N=2 supergravity}},\
  }\href {https://doi.org/10.1016/0370-2693(92)90188-A} {\bibfield  {journal}
  {\bibinfo  {journal} {Phys. Lett. B}\ }\textbf {\bibinfo {volume} {278}},\
  \bibinfo {pages} {240} (\bibinfo {year} {1992})},\ \Eprint
  {https://arxiv.org/abs/hep-th/9112049} {arXiv:hep-th/9112049} \BibitemShut
  {NoStop}%
\bibitem [{\citenamefont {Ceresole}\ \emph {et~al.}(1993)\citenamefont
  {Ceresole}, \citenamefont {D'Auria}, \citenamefont {Ferrara}, \citenamefont
  {Lerche},\ and\ \citenamefont {Louis}}]{Ceresole:1992su}%
  \BibitemOpen
  \bibfield  {author} {\bibinfo {author} {\bibfnamefont {A.}~\bibnamefont
  {Ceresole}}, \bibinfo {author} {\bibfnamefont {R.}~\bibnamefont {D'Auria}},
  \bibinfo {author} {\bibfnamefont {S.}~\bibnamefont {Ferrara}}, \bibinfo
  {author} {\bibfnamefont {W.}~\bibnamefont {Lerche}},\ and\ \bibinfo {author}
  {\bibfnamefont {J.}~\bibnamefont {Louis}},\ }\bibfield  {title} {\bibinfo
  {title} {{Picard-Fuchs equations and special geometry}},\ }\href
  {https://doi.org/10.1142/S0217751X93000047} {\bibfield  {journal} {\bibinfo
  {journal} {Int. J. Mod. Phys. A}\ }\textbf {\bibinfo {volume} {8}},\ \bibinfo
  {pages} {79} (\bibinfo {year} {1993})},\ \Eprint
  {https://arxiv.org/abs/hep-th/9204035} {arXiv:hep-th/9204035} \BibitemShut
  {NoStop}%
\bibitem [{\citenamefont {Andrianopoli}\ \emph {et~al.}(1997)\citenamefont
  {Andrianopoli}, \citenamefont {Bertolini}, \citenamefont {Ceresole},
  \citenamefont {D’Auria}, \citenamefont {Ferrara}, \citenamefont {Fré},\
  and\ \citenamefont {Magri}}]{Andrianopoli_1997}%
  \BibitemOpen
  \bibfield  {author} {\bibinfo {author} {\bibfnamefont {L.}~\bibnamefont
  {Andrianopoli}}, \bibinfo {author} {\bibfnamefont {M.}~\bibnamefont
  {Bertolini}}, \bibinfo {author} {\bibfnamefont {A.}~\bibnamefont {Ceresole}},
  \bibinfo {author} {\bibfnamefont {R.}~\bibnamefont {D’Auria}}, \bibinfo
  {author} {\bibfnamefont {S.}~\bibnamefont {Ferrara}}, \bibinfo {author}
  {\bibfnamefont {P.}~\bibnamefont {Fré}},\ and\ \bibinfo {author}
  {\bibfnamefont {T.}~\bibnamefont {Magri}},\ }\bibfield  {title} {\bibinfo
  {title} {N = 2 supergravity and n = 2 super yang-mills theory on general
  scalar manifolds: Symplectic covariance gaugings and the momentum map},\
  }\href {https://doi.org/10.1016/s0393-0440(97)00002-8} {\bibfield  {journal}
  {\bibinfo  {journal} {Journal of Geometry and Physics}\ }\textbf {\bibinfo
  {volume} {23}},\ \bibinfo {pages} {111–189} (\bibinfo {year}
  {1997})}\BibitemShut {NoStop}%
\bibitem [{\citenamefont {Cecotti}(1990)}]{Cecotti:1989kn}%
  \BibitemOpen
  \bibfield  {author} {\bibinfo {author} {\bibfnamefont {S.}~\bibnamefont
  {Cecotti}},\ }\bibfield  {title} {\bibinfo {title} {{$N=2$ Supergravity, Type
  IIB Superstrings and Algebraic Geometry}},\ }\href
  {https://doi.org/10.1007/BF02098274} {\bibfield  {journal} {\bibinfo
  {journal} {Commun. Math. Phys.}\ }\textbf {\bibinfo {volume} {131}},\
  \bibinfo {pages} {517} (\bibinfo {year} {1990})}\BibitemShut {NoStop}%
\bibitem [{\citenamefont {Cecotti}(2020)}]{Cecotti:2020rjq}%
  \BibitemOpen
  \bibfield  {author} {\bibinfo {author} {\bibfnamefont {S.}~\bibnamefont
  {Cecotti}},\ }\bibfield  {title} {\bibinfo {title} {{Special Geometry and the
  Swampland}},\ }\href {https://doi.org/10.1007/JHEP09(2020)147} {\bibfield
  {journal} {\bibinfo  {journal} {JHEP}\ }\textbf {\bibinfo {volume} {09}},\
  \bibinfo {pages} {147}},\ \Eprint {https://arxiv.org/abs/2004.06929}
  {arXiv:2004.06929 [hep-th]} \BibitemShut {NoStop}%
\bibitem [{\citenamefont {Banks}\ and\ \citenamefont
  {Seiberg}(2011)}]{Banks:2010zn}%
  \BibitemOpen
  \bibfield  {author} {\bibinfo {author} {\bibfnamefont {T.}~\bibnamefont
  {Banks}}\ and\ \bibinfo {author} {\bibfnamefont {N.}~\bibnamefont
  {Seiberg}},\ }\bibfield  {title} {\bibinfo {title} {{Symmetries and Strings
  in Field Theory and Gravity}},\ }\href
  {https://doi.org/10.1103/PhysRevD.83.084019} {\bibfield  {journal} {\bibinfo
  {journal} {Phys. Rev. D}\ }\textbf {\bibinfo {volume} {83}},\ \bibinfo
  {pages} {084019} (\bibinfo {year} {2011})},\ \Eprint
  {https://arxiv.org/abs/1011.5120} {arXiv:1011.5120 [hep-th]} \BibitemShut
  {NoStop}%
\bibitem [{\citenamefont {Cheng}\ \emph {et~al.}(2026)\citenamefont {Cheng},
  \citenamefont {Milam},\ and\ \citenamefont {Minasian}}]{Cheng:2025ikd}%
  \BibitemOpen
  \bibfield  {author} {\bibinfo {author} {\bibfnamefont {P.}~\bibnamefont
  {Cheng}}, \bibinfo {author} {\bibfnamefont {M.~N.}\ \bibnamefont {Milam}},\
  and\ \bibinfo {author} {\bibfnamefont {R.}~\bibnamefont {Minasian}},\
  }\bibfield  {title} {\bibinfo {title} {{Integral cubic form of 5D minimal
  supergravities and non-perturbative anomalies in 6D (1,0) theories}},\ }\href
  {https://doi.org/10.1007/JHEP09(2026)052} {\bibfield  {journal} {\bibinfo
  {journal} {JHEP}\ }\textbf {\bibinfo {volume} {09}},\ \bibinfo {pages}
  {052}},\ \Eprint {https://arxiv.org/abs/2509.18042} {arXiv:2509.18042
  [hep-th]} \BibitemShut {NoStop}%
\end{thebibliography}%

\end{document}